\documentclass{iopjournal}
\usepackage{amsmath}
\usepackage{graphicx}
\usepackage{dcolumn}
\usepackage{bm}
\usepackage{changes}

\begin{document}
\pagestyle{plain}

\title{BOUT++-K: A kinetic--fluid hybrid extension of BOUT++}

\author{Kaixuan Fan$^{1,*}$\orcid{0000-0002-2751-8809}, Chang Liu$^{2}$\orcid{0000-0002-6747-955X}, Xueqiao Xu$^3$\orcid{0000-0003-1838-9790}, Yang Chen$^{4}$\orcid{0000-0000-0000-0000}, Jian Bao$^{5}\orcid{0000-0002-2890-0700}$, Yao Zhou$^{1}$\orcid{0000-0002-3616-2912
}, Yanlong Li$^{6}$\orcid{0000-0002-3607-7654}, and Tianyang Xia$^{6}$ }


\affil{$^1$Institute of Natural Science, School of Physics and Astronomy, Shanghai Jiao Tong University, Shanghai 200240, China}

\affil{$^2$School of Physics, Peking University, Beijing 100871, China}

\affil{$^3$Lawrence Livermore National Laboratory, Livermore, CA 94551, USA}

\affil{$^4$University of Colorado at Boulder, Boulder, Colorado 80309, USA}

\affil{$^5$Beijing National Laboratory for Condensed Matter Physics and CAS Key Laboratory of Soft Matter Physics, Institute of Physics, Chinese Academy of Sciences, Beijing 100190, China}

\affil{$^6$Institute of Plasma Physics, Chinese Academy of Sciences, Hefei 230031, China}

\affil{$^*$Author to whom any correspondence should be addressed.}

\email{kxfan@sjtu.edu.cn}


\begin{abstract}

We present BOUT++-K, a hybrid extension of BOUT++ that couples a gyrokinetic description of energetic particles to a reduced two-fluid model of the bulk plasma. A $\delta f$ particle-in-cell module advances energetic particles in the evolving electromagnetic fields and deposits the parallel and perpendicular energetic particle pressure perturbations on the shared field-aligned mesh. The pressure perturbations feed back on the bulk plasma via the vorticity equation. Single particle tests reproduce the orbits characteristics of passing and trapped particles.  Markers are recycled at both radial boundary, resetting weight to be zero. We also benchmark linear simulations of reversed-shear Alfvén eigenmodes (RSAEs) using the equilibrium from DIII-D discharge \#159243 at $805\,\mathrm{ms}$. For toroidal Alfvén eigenmodes (TAEs), we perform linear simulations using the International Tokamak Physics Activity (ITPA) equilibrium. The results for both instabilities agree well with those from other codes, supporting the capability of BOUT++-K for Alfvén eigenmode studies and as a baseline for BOUT++ hybrid simulation development.

\end{abstract}

\section{Introduction}
\label{sec:introduction}

Energetic ions produced by neutral-beam injection or fusion reactions can exchange energy resonantly with Alfv\'en eigenmodes. When this drive exceeds damping, the modes grow and can redistribute the fast ions that sustain them~\cite{gorelenkov2014energetic,chen2016physics,van2011measurements}. In DIII-D experiments with several overlapping Alfv\'en eigenmodes, the fast-ion density profiles changed little as the drive increased above a critical threshold~\cite{collins2016observation}. The two eigenmode families considered here have distinct spatial structures. Reversed-shear Alfv\'en eigenmodes (RSAEs) localize near the minimum of the safety-factor profile, and their frequencies are sensitive to the value of that minimum~\cite{berk2001theoretical,breizman2003theory}. Toroidicity-induced Alfv\'en eigenmodes (TAEs) can form in the gap opened in the shear-Alfv\'en continuum by toroidal coupling of adjacent poloidal harmonics~\cite{cheng1986low}.

Hybrid kinetic--magnetohydrodynamic (MHD) models describe the bulk plasma as a fluid while retaining the kinetic response of energetic ions. This approach is a conventional way to study alpha-particle-driven TAEs~\cite{park1992three,briguglio1995hybrid, fu2006global}. In the pressure-coupling formulation, the energetic-ion pressure tensor supplies a force on the MHD fluid. M3D-C1-K supports both pressure and current coupling~\cite{liu2022hybrid}, while JOREK uses a full-$f$ particle model with anisotropic pressure coupling and has been benchmarked on the circular-tokamak TAE~\cite{bogaarts2022development}. GMEC computes the perturbed energetic-ion pressure from $\delta f$ markers on a field-aligned mesh and has applied this model to both TAEs and RSAEs~\cite{liu2024development,liu2026cugmec}.

BOUT++ provides field-aligned fluid models of tokamak edge plasmas and has been used to study peeling--ballooning instabilities and edge-localized mode (ELM) crashes~\cite{dudson2009bout++,xu2010nonlinear,dudson2011simulation}. Its test-particle module has also been used to follow impurity-ion orbits in prescribed fields in divertor geometry~\cite{xiao2019impurity}. Fast-ion loss measurements in ASDEX Upgrade revealed a population of beam ions that gained tens of keV during ELMs~\cite{galdnquiroga2018beam}. Nonlinear hybrid simulations with MEGA found that resonant energy and momentum exchange with edge fast ions could in turn alter the ELM amplitude and crash timing~\cite{domnguezpalacios2025effect}. These results motivate incorporating energetic-ion feedback into the BOUT++ fluid models.

In this work, we introduce BOUT++-K, a kinetic--fluid extension of BOUT++ that evolves a selected ion population kinetically. Here we apply it to energetic ions. Gyrokinetic markers sample the electromagnetic fields on the BOUT++ field-aligned mesh. Their $\delta f$ weights supply the parallel and perpendicular pressure perturbations on the same mesh, and these moments enter the reduced-MHD vorticity equation.
Single-particle orbits and marker recycling are tested first. After that we assess the coupled model against two published linear benchmarks. For the RSAEs in DIII-D discharge~\#159243 at $805\,\mathrm{ms}$, a multi-code comparison found closer agreement in the real frequencies than in the growth rates of the dominant modes~\cite{taimourzadeh2019verification}. Landau-fluid calculations with MAS also examined the structure and damping of the $n=4$ RSAE in this equilibrium~\cite{Bao_2023}. We use the DIII-D case to test radial localization and the variation of frequency and growth rate with toroidal mode number. The circular-tokamak $n=6$ TAE benchmark provides a complementary test of poloidal harmonic coupling and of the dependence of frequency and growth rate on energetic-ion temperature~\cite{konies2018benchmark,liu2022hybrid}. We also examine the sensitivity of the TAE growth rate to hyper-resistivity.

The paper is organized as follows. We first introduce the reduced-MHD equations and kinetic pressure coupling in Section~\ref{sec:fluid}.
The energetic-ion gyrokinetic model, including the distribution-function evolution and pressure moments, is described in Section~\ref{sec:ep}. Single-particle orbit and marker-recycling tests are presented in Section~\ref{sec:single}. The coupled model is then benchmarked against published RSAE calculations for a DIII-D equilibrium in Section~\ref{sec:rsae}. Section~\ref{sec:tae} extends the comparison to a TAE benchmark, examining the dependence on EP temperature and the sensitivity to hyper-resistivity. The main findings and directions for further development are summarized in Section~\ref{sec:conclusions}. Supporting details on normalization, field-aligned coordinates and numerical implementation are provided in Appendices~\ref{apx:normalization}, \ref{apx:coordinate} and~\ref{sec:numerics}, respectively.

\section{Background plasma fluid model with kinetic particle pressure coupling}
\label{sec:fluid}

A hybrid-simulation scheme is used in BOUT++-K. 
The background plasma is described by reduced two-fluid equations for the magnetic flux $\psi$, vorticity $U$, and thermal pressure $P$ of the bulk plamsa. The energetic-particle contribution enters through a pressure-coupling source. The control equations for simulation are
\begin{equation}
  \frac{\partial}{\partial t}\psi = -\frac{1}{B_0}\nabla_\parallel \phi
     - \frac{\eta}{B_0} j_\parallel+ \frac{\eta_\mathrm{H}}{B_0} \nabla_\perp ^2 j_\parallel,
    \label{eq:psi-fluid}
\end{equation}
\begin{equation}
  \frac{\partial }{\partial t} U =B_0^2 \nabla_\parallel 
  \left( \frac{J_\parallel}{B_0} \right)
    + 2 \boldsymbol{b} \times \boldsymbol{\kappa}\cdot\nabla P
    +S_{\mathrm{EP}}+ \nu_\parallel\nabla_\parallel^2 U + \nu_\perp \nabla_\perp^2U ,
    \label{eq:fluid-vorticity}
\end{equation}
\begin{equation}
  \frac{\partial }{\partial t} P =- V_\mathrm{E}\cdot\nabla P
    -2\frac{\beta_\mathrm{c}}{B}\boldsymbol{b}\times\boldsymbol{\kappa}\cdot\nabla\phi.
    \label{eq:p-fluid}
\end{equation}
\begin{equation}
   U = \frac{m_i n_i}{B}  \left( \nabla_\perp^2\phi + \frac{1}{n_i} \nabla_\perp n_i\cdot\nabla_\perp\phi + \frac{1}{Z e n_i}\nabla_\perp^2 \delta P_i \right), 
\end{equation}
\begin{equation}
   J_\parallel = J_{\parallel 0} +  j_\parallel,\qquad  j_\parallel= - \frac{1}{\mu_0}\nabla_\perp^2 \left(B_0\psi \right)
\end{equation}
where $n_i$ is the background ion density, $P=P_0 + \delta P$ is the total pressure with $P_0$ and $\delta P$ to be the equilibrium and perturbed background pressure, $J_{\parallel 0}$ is the equilibrium current, $B_0$ is the equilibrium magnetic field, and $\psi=A_\parallel/B_0$. 
$\delta P_i$ is perturbed ion pressure of background plasma and contributes to a diamagnetic term in the vorticity which induces two-fluid effect.
$A_\parallel$ denotes the the parallel component of the perturbed magnetic vector potential and perpendicular component is neglected. The coefficient $\beta_\mathrm{c}$ is
\begin{equation}
  \beta_c  =\frac{\gamma_{\rm GK}P}{1+\gamma_{\rm GK}P_0/(2B_0^2)},
\end{equation}
which is corresponding to the high-$\beta$ reduced MHD compressibility closure~\cite{hazeltine2003plasma}. Here $\gamma_{\mathrm{GK}}$ is the gyrokinetic specific heat ratio~\cite{bao2020effects}. The gyrokinetic specific heat ratio is defined as,
\begin{equation}
  \gamma_{\rm{GK}}  =\frac{P_{e0}+1.75P_{i0}}{P_{e0}+P_{i0}},
  \label{eq:gamma-gk}
\end{equation}
where $P_{e0}=n_{e0}T_{e0}$ and $P_{i0}=n_{i0}T_{i0}$ are electron and ion pressure respectively. Thus $\beta_{c}\simeq\gamma_{\rm GK}P$ when
$P_0/(2B_0^2)\ll1$. 
Therefore, in the low-$\beta$ limit the compressibility term in
Eq.~\eqref{eq:p-fluid} is the reduced representation of $-\gamma P\nabla\cdot  \boldsymbol{V}_E$. $\boldsymbol{V}_\mathrm{E}$ denotes the $\boldsymbol{E}\times \boldsymbol{B}$ drift velocity, $\boldsymbol{V}_\mathrm{E} = -\nabla\phi\times\boldsymbol{B}/B^2$. A constant adiabatic heat ratio $\gamma=5/3$ is also available in the code.
However, the equilibrium mean flow by equilibrium electrostatic potential $\Phi_0$ and that by external electric field~\cite{zhang2019edge} are not included here. 

The energetic particle contribution is involved by pressure coupling which is a source term $S_{\mathrm{EP}}$ in vorticity equation\cite{liu2024development},
\begin{equation}
    S_{\mathrm{EP}} = 2\boldsymbol{b}\times\boldsymbol{\kappa}\cdot\nabla \left( \frac{\delta P_{\mathrm{EP}\parallel} + \delta P_{\mathrm{EP}\perp}}{2} \right),
\end{equation}
where $\delta P_{\mathrm{EP}\parallel}$ and $\delta P_{\mathrm{EP}\perp}$ are the perturbed parallel and perpendicular pressure deposited by energetic particles. 
 
The equilibrium torsion is not obtained
by directly differencing $\boldsymbol{b}$ near the magnetic axis.  It is reconstructed
from the equilibrium current,
\begin{equation}
  \tau=\boldsymbol{b}\cdot\nabla\times\boldsymbol{b}
  =\frac{\mu_0J_{\parallel0}}{B_0},
  \label{eq:torsion}
\end{equation}
and
\begin{equation}
  \nabla\times\boldsymbol{b}=(\boldsymbol{b}\times\boldsymbol{\kappa})_\perp+\tau\boldsymbol{b}.
  \label{eq:curl-b}
\end{equation}
The interpolated $\boldsymbol{b}$ is renormalised in the local metric, and the small discrete parallel component of $\boldsymbol{b}\times\boldsymbol{\kappa}$ is projected out before Eq.~\eqref{eq:curl-b} is formed.

The parallel unit vector and curvature are
\begin{equation}
  \boldsymbol{b}=\frac{\boldsymbol{B}_0}{B_0},\qquad
  \boldsymbol{\kappa}=\boldsymbol{b}\cdot\nabla \boldsymbol{b}.\qquad
\end{equation}
The perturbation of magnetic field is calculated by
\begin{equation}
\begin{aligned}
        \delta \boldsymbol{B} & = \nabla \times (A_\parallel \boldsymbol{b}) = \nabla A_\parallel \times \boldsymbol{b}+A_\parallel\nabla\times\boldsymbol{b}\\
    & = \nabla A_\parallel \times \boldsymbol{b} + A_\parallel \left(\boldsymbol{b}\times \boldsymbol{\kappa} + \frac{\mu_0 J_{\parallel 0}}{B_0}  \boldsymbol{b}\right).
    \label{eq:delta B expression}
\end{aligned}
\end{equation}
The parallel gradient is denoted by
\begin{equation}
    \nabla_\parallel = (\boldsymbol{b} + \delta \boldsymbol{B}/B_0 )\cdot \nabla.
\end{equation}
In comparison with the previous BOUT++ simulation models~\cite{xu2010nonlinear,zhu2021drift}, the second and third terms on the RHS of Eq.(\ref{eq:delta B expression}) are additional. Therefore, the parallel magnetic perturbation is also partially included. The perpendicular and parallel magnetic perturbation are
\begin{align}
  \delta \boldsymbol{B}_\perp
  &=\nabla A_\parallel\times\boldsymbol{b}
    +A_\parallel(\boldsymbol{b}\times\boldsymbol{\kappa}),
  \label{eq:delta-b-perp}\\
  \delta \boldsymbol{B}_\parallel & = {B}_{1\parallel}\boldsymbol{b}=A_\parallel\tau \boldsymbol{b}.
  \label{eq:b1parallel}
\end{align}

\section{Energetic-particle gyrokinetic model}
\label{sec:ep}

\subsection{Magnetic geometry and gyrocenter characteristics}
\label{subsec:characteristics}

The energetic particles have mass $m_{\rm EP}$ and charge $q_{\rm EP}$. The magnetic perturbation and equilibrium geometry are those introduced in Section~\ref{sec:fluid}. The parallel component associated with $A_\parallel\boldsymbol b$ is a consequence of that geometry rather than an independently evolved compressional magnetic-field variable.

The electric field is
\begin{equation}
  \boldsymbol E_1=-\nabla\phi
       -\frac{\partial A_\parallel}{\partial t}\boldsymbol b.
  \label{eq:electric-field}
\end{equation}
In the fluid-consistent parallel-electric-field treatment, the parallel electrostatic term uses the same discrete parallel derivative as the fluid induction equation. The inductive term is obtained from that equation at the same field state. This matching cancels the ideal contributions to $E_\parallel$ at the discrete-operator level and retains the non-ideal contributions, including resistivity and hyper-resistivity.

Finite Larmor Radius (FLR) effects are represented by averages of the perturbation fields around a local Larmor ring. Let $\overline{\boldsymbol E}=\langle\boldsymbol E_1\rangle_{\rho_L}$ and
\begin{equation}
  \boldsymbol B^*=
    \left(B_0+\langle B_{1\parallel}\rangle_{\rho_L}\right)\boldsymbol b
    +\mathsf P_\perp\langle\delta\boldsymbol B_\perp\rangle_{\rho_L}
    +\frac{m_{\rm EP}v_\parallel}{q_{\rm EP}}\nabla\times\boldsymbol b,
  \label{eq:bstar-def}
\end{equation}
where $\mathsf P_\perp=\mathsf I-\boldsymbol b\boldsymbol b$ projects the gathered perturbation onto the plane perpendicular to the gyrocenter field direction. $m_{\mathrm{EP}}$ and $q_{\mathrm{EP}}$ are the energetic-ion
mass and charge. Its parallel projection is
\begin{equation}
  B_\parallel^*=\boldsymbol b\cdot\boldsymbol B^*
    =B_0+\langle B_{1\parallel}\rangle_{\rho_L}
       +\frac{m_{\rm EP}v_\parallel}{q_{\rm EP}}\tau.
  \label{eq:bstar-parallel}
\end{equation}
In the gyrokinetic equations, the magnetic-moment force is
\begin{equation}
  \boldsymbol{\mathcal G}_\mu=\nabla B_0
      +\langle\nabla B_{1\parallel}\rangle_{\rho_L/\sqrt2}.
  \label{eq:magnetic-moment-gradient}
\end{equation}
The equilibrium quantities in Eqs.~\eqref{eq:bstar-def}--\eqref{eq:magnetic-moment-gradient} are evaluated at the gyrocenter. The separate $\rho_L/\sqrt2$ average represents the magnetic-moment response~\cite{Chen_2019}.

Energetic ions are described by a gyrokinetic model in the five-dimensional phase space $(\boldsymbol{X},v_\parallel,\mu)$, where $\boldsymbol{X}$ is the gyrocenter position, $v_\parallel$ is the parallel velocity, and $\mu$ is the magnetic moment. The gyrocenter characteristics are
\begin{align}
 \dot {\boldsymbol X} \equiv \frac{\mathrm{d}}{\mathrm{dt}}{\boldsymbol X}
  &=\frac{1}{B_\parallel^*}
    \left[v_\parallel\boldsymbol B^*
    -\boldsymbol b\times\left(
      \overline{\boldsymbol E}-\frac{\mu}{q_{\rm EP}}\boldsymbol{\mathcal G}_\mu
    \right)\right],
    \label{eq:xdot-full}\\
  \dot {v_\parallel} \equiv  \frac{\mathrm{d}}{\mathrm{dt}} v_\parallel
  &=\frac{\boldsymbol B^*}{m_{\rm EP}B_\parallel^*}\cdot
    \left(q_{\rm EP}\overline{\boldsymbol E}
      -\mu\boldsymbol{\mathcal G}_\mu\right),
  \qquad \dot{\mu}\equiv\frac{\mathrm{d}}{\mathrm{dt}}\mu=0.
  \label{eq:vdot-full}
\end{align}
The magnetic moment labels perpendicular velocity in the equilibrium-field representation,
\begin{equation}
  \mu=\frac{m_{\rm EP}v_\perp^2}{2B_0}.
  \label{eq:equilibrium-energy}
\end{equation}
Setting the perturbation fields to zero gives the equilibrium characteristics,
\begin{equation}
  \boldsymbol B_0^* =\boldsymbol B_0
       +\frac{m_{\rm EP}v_\parallel}{q_{\rm EP}}\nabla\times\boldsymbol b,
       \qquad B_{\parallel0}^*=\boldsymbol b\cdot\boldsymbol B_0^*,
       \label{eq:equilibrium-bstar}
\end{equation}
Therefore, for the unperturbed orbit particles, motion is determined by
\begin{align}
      \frac{\mathrm{d}}{\mathrm{dt}}{\boldsymbol X}_0
  &=\frac{v_\parallel\boldsymbol B_0^*
       +(\mu/q_{\rm EP})\boldsymbol b\times\nabla B_0}
       {B_{\parallel0}^*},
       \label{eq:xdot-equilibrium}\\
  \frac{\mathrm{d}}{\mathrm{dt}} v_{\parallel0}
  &=-\frac{\mu\boldsymbol B_0^*}{m_{\rm EP}B_{\parallel0}^*}\cdot\nabla B_0.
       \label{eq:vdot-equilibrium}
\end{align}
The full and equilibrium characteristics are evaluated at the same marker state to form the perturbation operator used below.

\subsection{Reference distribution and $\delta f$ weights}
\label{subsec:deltaf-weight}

The particle distribution is decomposed as $f=f_0+\delta f$ and the weight is defined as
\begin{equation}
  w=\frac{\delta f}{f}=1-\frac{f_0}{f}.
  \label{eq:relative-marker-weight}
\end{equation}
For collisionless evolution, $\mathrm{D}f/\mathrm{D}t=0$, where
\begin{equation}
  \frac{\rm D}{\rm Dt}=\frac{\partial}{\partial t}
    +\dot{\boldsymbol X}\cdot\nabla
    +\dot v_\parallel\frac{\partial}{\partial v_\parallel}.
  \label{eq:gyrocentre-kinetic-equation}
\end{equation}
Differentiating Eq.~\eqref{eq:relative-marker-weight} gives
\begin{equation}
  \frac{\mathrm{d} w}{\mathrm{d} t}=-\frac{1}{f}\frac{ \mathrm{D} f_0}{ \mathrm{D} t} =-(1-w)\frac{\mathrm{D}\ln f_0}{ \mathrm{D} t}.
  \label{eq:exact-relative-weight}
\end{equation}
The factor $(1-w)$ follows from the total-distribution denominator. It is retained in the nonlinear formulation~\cite{liu2022hybrid}.

The prescribed reference distribution is an isotropic local Maxwellian,
\begin{equation}
  f_0(\boldsymbol X,v_\parallel,\mu)=n_0(\boldsymbol X)
  \left[\frac{m_{\rm EP}}{2\pi T_0(\boldsymbol X)}\right]^{3/2}
  \exp\!\left(-\frac{H_0}{T_0(\boldsymbol X)}\right),\quad H_0=\frac{m_{\rm EP}v_\parallel^2}{2}+\mu B_0
  \label{eq:local-maxwellian}
\end{equation}
Here $n_0$ and $T_0$ are the reference energetic particle density and temperature. A prescribed number of markers is loaded per retained physical cell; the density profile is represented by their sampling weights. {We prescribe a time-independent local Maxwellian $f_0$. Finite-width equilibrium orbits can sample its radial gradients, giving $L_0 f_0\ne0$ even when $\partial_t f_0=0$. In the weight evolution, we omit this equilibrium-orbit contribution and retain the weight source $-\delta L\ln f_0$ driven by the perturbed fields.}
Therefore, rewrite $\mathrm{D}/\mathrm{D}t=\partial/\partial t+\delta L$ for local Maxwellian initial distribution, with
\begin{align}
  \delta L =\delta\dot{\boldsymbol X}\cdot\nabla
          +\delta\dot v_\parallel\frac{\partial}{\partial v_\parallel},
          \label{eq:delta-operator}
\end{align}
where,
\begin{equation}
    \delta\dot{\boldsymbol X} =\dot{\boldsymbol X}-\dot{\boldsymbol X}_0,
  \qquad
  \delta\dot v_\parallel=\dot v_\parallel-\dot v_{\parallel0}.
  \label{eq:delta-characteristics}
\end{equation}
The differences in Eq.~\eqref{eq:delta-characteristics} are between characteristics at one phase-space position, not between two independently integrated trajectories. Under the stationary-reference approximation, $\partial f_0/\partial t=0$, the weight equation becomes
\begin{equation}
  \frac{\mathrm{d} w}{\mathrm{d}t}=-(1-w)\,\delta L\ln f_0,
  \label{eq:nonlinear-weight}
\end{equation}
with
\begin{align}
  \delta L\ln f_0={}&\delta\dot{\boldsymbol X}\cdot
  \left[\nabla\ln n_0
    +\left(\frac{H_0}{T_0}-\frac32\right)\nabla\ln T_0
    -\frac{\mu}{T_0}\nabla B_0\right]
    \nonumber -\frac{m_{\rm EP}v_\parallel}{T_0}\,\delta\dot v_\parallel.
  \label{eq:delta-l-logf}
\end{align}
Spatial derivatives are taken at fixed $v_\parallel$ and $\mu$. A local Maxwellian with radial gradients is generally not stationary along finite-width equilibrium orbits. Equation~\eqref{eq:nonlinear-weight} adopts the stationary-reference approximation by retaining the perturbation-induced source and omitting $\partial\ln f_0/\partial t$; Eq.~\eqref{eq:exact-relative-weight} gives the corresponding expression without that approximation.
The resulting marker weights are used to evaluate the energetic-particle pressure moments, as described in the next subsection.


\begin{figure}[tbp]
  \centering
  \includegraphics[width=0.95\linewidth]{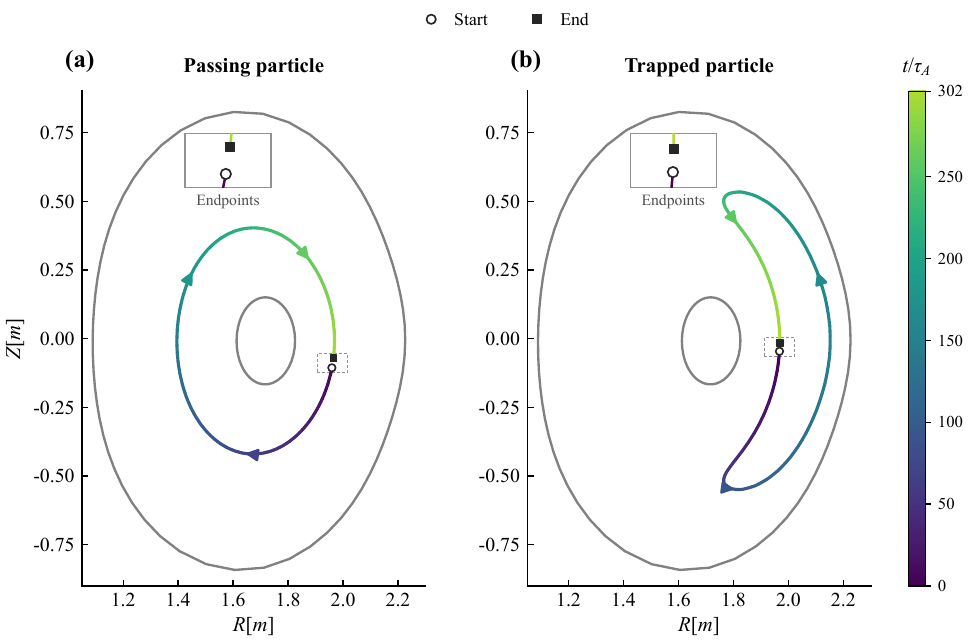}
  \caption{Single-particle trajectories in the DIII-D equilibrium.
  (a) Passing orbit with $\widehat v_\parallel=0.05$ and
  $\widehat\mu=0.001$. (b) Trapped orbit with
  $\widehat v_\parallel=0.05$ and $\widehat\mu=0.01$. Open circles and
  filled squares mark the initial and final positions, respectively.
  Trajectory colour indicates $t/\tau_A$, and the grey curves show the
  radial boundaries of the computational domain.}
  \label{fig:single-particle-orbits}
\end{figure}

\begin{figure}[tbp]
  \centering
  \includegraphics[width=0.95\linewidth]{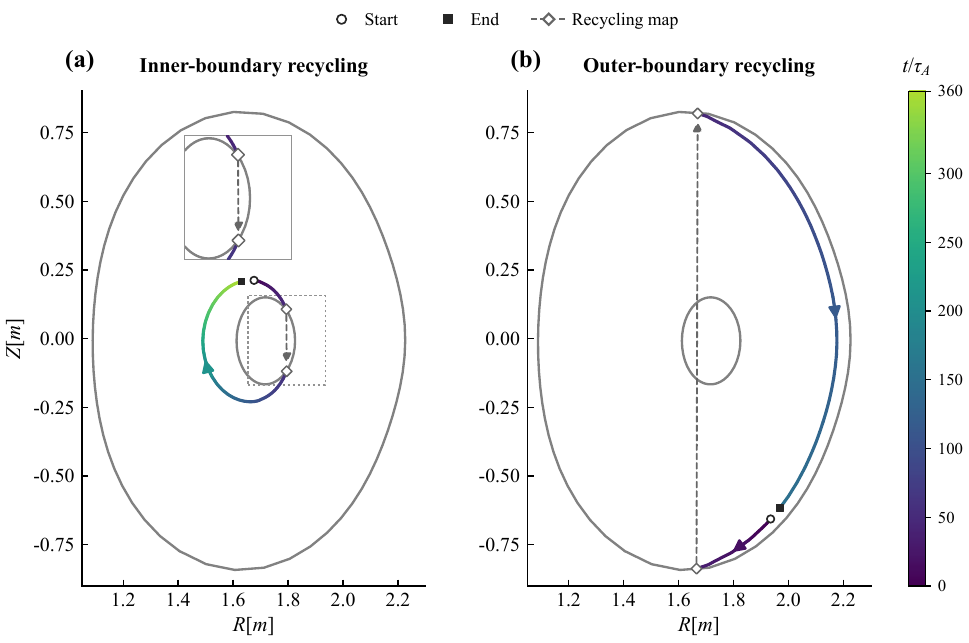}
  \caption{Representative trajectories with symmetry-based recycling
  at (a) the inner and (b) the outer radial boundary. Open circles and
  filled squares denote initial and final positions, respectively,
  and colour indicates $t/\tau_A$. The grey curves delimit the radial
  domain. The jump in poloidal position is the map in
  Eq.~\eqref{eq:reinjection}, which preserves the physical toroidal
  angle.}
  \label{fig:particle-reinjection}
\end{figure}

\subsection{FLR averaging and pressure deposition}
\label{subsec:ep-pressure-deposition}


Let $g$ denote the marker sampling distribution, defined with respect
to the same phase-space measure as $f$, including the gyrocenter
Jacobian. For a marker at $\boldsymbol Z_p=(\boldsymbol X_p,
v_{\parallel p},\mu_p)$, the total sampling weight $F_p$ and the
perturbation weight $\delta W_p$ are
\begin{equation}
  F_p=\left.\frac{f}{g}\right|_{\boldsymbol Z_p},
  \qquad
  \delta W_p=\left.\frac{\delta f}{g}\right|_{\boldsymbol Z_p}
            =F_p w_p.
  \label{eq:deposited-marker-weight}
\end{equation}
The normalization of $g$ accounts for the finite number of markers used to sample the distribution.

At loading ($t=0$), we set $w_p=0$ for every marker, so that $f=f_0$ at each sampled phase-space point. The total sampling weight assigned to marker $p$ at that time is
\[
  W_{0p}\equiv
  \left.\frac{f_0(\boldsymbol Z_p(t))}
             {g(\boldsymbol Z_p(t),t)}\right|_{t=0}.
\]
During collisionless, source-free evolution, $f$ and $g$ are transported along the same gyrocenter characteristics. Their ratio therefore retains its loading value, $F_p=W_{0p}$, and the weight entering the perturbed pressure moments is $\delta W_p(t)=W_{0p}w_p(t)$.

To include finite-Larmor-radius effects in the pressure deposition,
we average the deposition shape function over the Larmor ring of
each marker.
The physical Larmor radius is
\begin{equation}
  \rho_L=\frac{\sqrt{2m_{\rm EP}\mu B_0}}{|q_{\rm EP}|B_0}.
  \label{eq:larmor-radius}
\end{equation}
A local perpendicular frame is constructed from a radial seed $\boldsymbol s=\nabla x/\sqrt{g^{xx}}$,
\begin{equation}
  \boldsymbol e_1=\frac{\boldsymbol s-(\boldsymbol s\cdot\boldsymbol b)\boldsymbol b}
  {|\boldsymbol s-(\boldsymbol s\cdot\boldsymbol b)\boldsymbol b|},
  \qquad \boldsymbol e_2=\boldsymbol b\times\boldsymbol e_1,
\end{equation}
where $x$ is the radial coordinate in the BOUT++ field-aligned coordinate system. The coordinate is described in details in Appendix \ref{apx:coordinate}. For $N_{\rm gyro}$ equally spaced gyro-angles,
\begin{equation}
  \boldsymbol X_\ell=\boldsymbol X+\rho_L
    (\cos\alpha_\ell\boldsymbol e_1+\sin\alpha_\ell\boldsymbol e_2),
  \qquad \alpha_\ell=\frac{2\pi\ell}{N_{\rm gyro}},
  \label{eq:gyro-ring}
\end{equation}
and the average of a field $Q$ is
\begin{equation}
  \langle Q\rangle_{\rho_L}
    =\frac{1}{N_{\rm valid}}\sum_{\ell\in\mathcal V}Q(\boldsymbol X_\ell).
  \label{eq:gyroaverage}
\end{equation}
To account for the finite Larmor radius, we sample the perturbed fields at 4 equally spaced gyrophases on the Larmor ring, $N_{\mathrm{gyro}}=4$. In the zero-Larmor-radius (ZLR) limit, the gyroaverage reduces to the local field value, $\langle Q\rangle_{\rho_L=0}=Q(\boldsymbol X)$.

The parallel and perpendicular EP pressure moments specify the
gyrotropic pressure tensor relative to the equilibrium field direction
$\boldsymbol b$,
\begin{equation}
  \delta\mathsf P_{\rm EP }
   =\delta P_{{\rm EP}\perp}\mathsf I
    +(\delta P_{{\rm EP}\parallel}-\delta P_{{\rm EP}\perp})
      \boldsymbol b\boldsymbol b.
  \label{eq:ep-pressure-tensor}
\end{equation}
BOUT++-K deposits the parallel and perpendicular moments separately on the fluid mesh. In the reduced-MHD closure of Eq. (8), their arithmetic mean, \((\delta P_{{\rm EP}\parallel}+\delta P_{{\rm EP}\perp})/2\), enters the curvature source in the vorticity equation. For an isotropic perturbation, \(\delta P_{{\rm EP}\parallel}=\delta P_{{\rm EP}\perp}\), the EP source has the same form as the thermal-pressure curvature term.
The two moments are obtained from $\delta f$ as
\begin{subequations}
\label{eq:ep-pressure-continuous}
\begin{align}
  \delta P_{{\rm EP}\parallel}(\boldsymbol X,t)
   &=\int m_{\rm EP}v_\parallel^2\,\delta f\,\mathrm d^3v,\\
  \delta P_{{\rm EP}\perp}(\boldsymbol X,t)
   &=\int\mu B_0\,\delta f\,\mathrm d^3v
     =\frac12\int m_{\rm EP}v_\perp^2\,\delta f\,\mathrm d^3v.
\end{align}
\end{subequations}
The discrete moments use $\delta W_p=F_pw_p$,
\begin{subequations}
\label{eq:ep-pressure-discrete}
\begin{align}
  \delta P_{{\rm EP}\parallel,i}
   &=\frac{1}{V_i}\sum_p F_pw_p\,m_{\rm EP}v_{\parallel p}^2\,
     \overline S_{ip},\\
  \delta P_{{\rm EP}\perp,i}
   &=\frac{1}{V_i}\sum_p F_pw_p\,\mu_pB_0(\boldsymbol X_p)\,
     \overline S_{ip},
\end{align}
\end{subequations}
where $V_i=|\mathcal J_i\Delta x_i\Delta y_i\Delta z_i|$ is the physical mesh volume. These equations use dimensional quantities.
Let $S_i(\boldsymbol X)$ be the cloud-in-cell (CIC) weight for depositing at mesh point $i$ from position $\boldsymbol X$. In the zero-Larmor-radius limit, $\overline S_{ip}=S_i(\boldsymbol X_p)$, where $\boldsymbol X_p$ is the gyrocenter position. With finite-Larmor-radius averaging,
\begin{equation}
  \overline S_{ip}
  = \frac{1}{N_{{\rm valid},p}}
    \sum_{\ell\in\mathcal V_p} S_i(\boldsymbol X_{p\ell}),
\end{equation}
where $\boldsymbol X_{p\ell}$ is the position of quadrature point $\ell$ on the Larmor ring of marker $p$, and $N_{{\rm valid},p}$ is the number of valid ring points in $\mathcal V_p$. For the four-point quadrature with all points inside the radial domain, each point contributes with weight $1/4$.

If no ring point lies inside the radial domain, deposition falls back to the gyrocenter. The normalized shapes satisfy $\sum_i\overline S_{ip}=1$, giving, for example,
\begin{equation}
  \sum_iV_i\delta P_{{\rm EP}\parallel,i}
     =\sum_p F_pw_p\,m_{\rm EP}v_{\parallel p}^2.
  \label{eq:deposition-integral}
\end{equation}
Partition of unity therefore preserves each marker's contribution to the volume-integrated pressure moments during deposition.

The perpendicular moment in Eq.~\eqref{eq:ep-pressure-discrete} uses $B_0$ at the gyrocenter. It retains the $\mu B_0\delta f$ contribution and does not add separate $\mu B_{1\parallel}f_0$ or $\mu B_{1\parallel}\delta f$ terms. This reduced pressure closure is specified independently of the nonlinear factor in the weight equation and of the magnetic perturbations retained in the orbit equations. 

\begin{figure}[tbp]
  \centering
  \includegraphics[width=0.75\linewidth]{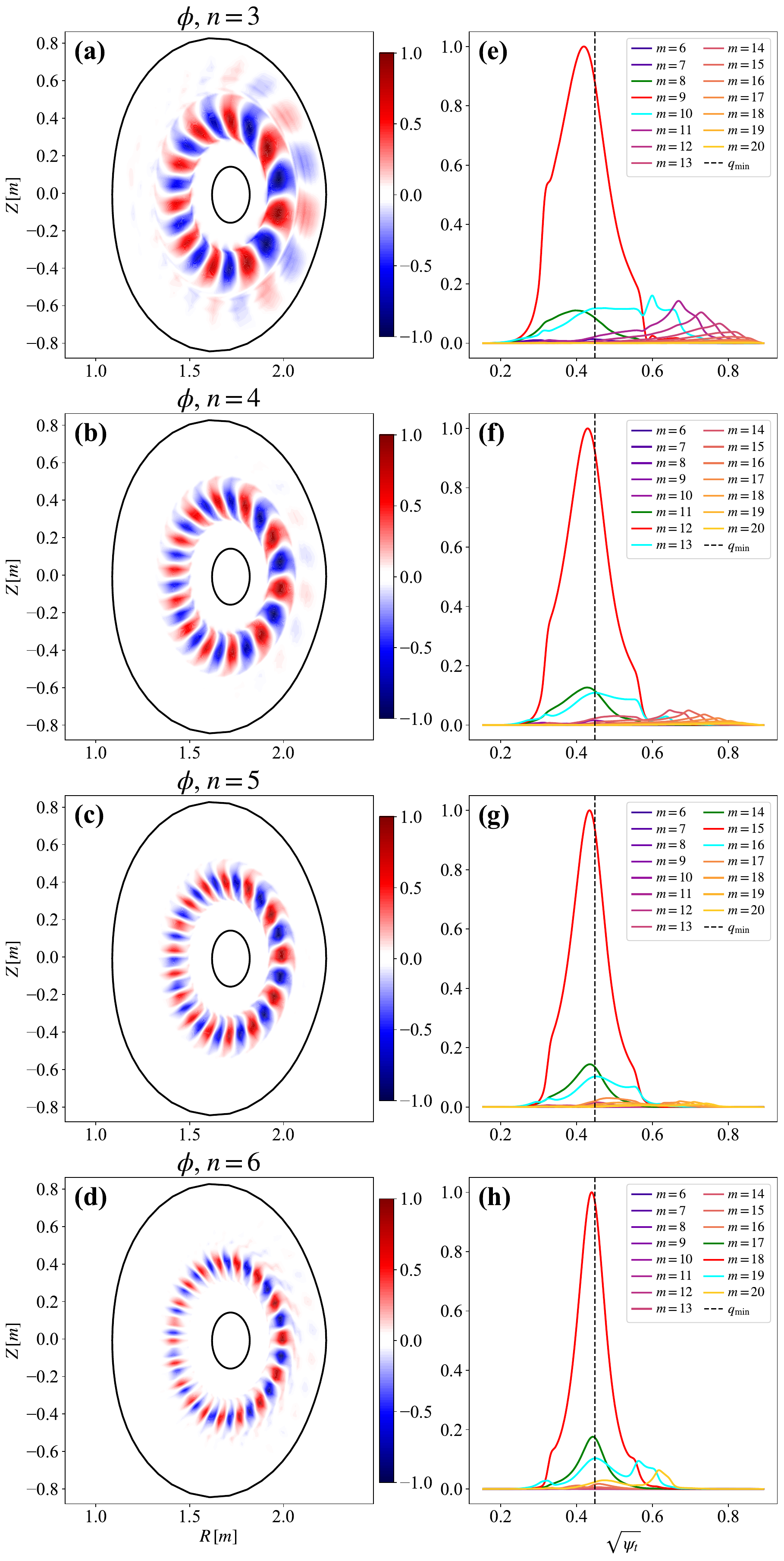}
  \caption{RSAE mode structures for $n=3,4,5,$ and $6$, from top to bottom. The left column shows the perturbed electrostatic potential in the poloidal plane. The right column shows radial envelopes of the poloidal harmonics which are normalized to the largest amplitude of perturbation. Vertical dashed lines indicate the position of the minimum safety factor.}
  \label{fig:rsae-mode-structures}
\end{figure}

\section{Single-particle tests}
\label{sec:single}

\subsection{Passing and trapped orbits}
\label{subsec:single-particle-orbits}

Single-particle calculations first examine the orbit response independently of the fluid--kinetic feedback. Markers are advanced in the equilibrium magnetic field reconstructed for DIII-D discharge \#159243 at $805\,\mathrm{ms}$, an equilibrium used in previous Alfv\'en-eigenmode studies~\cite{Bao_2023}. The same equilibrium is used for marker recycling tests and RSAE simulations below.

Fig.~\ref{fig:single-particle-orbits} compares two trajectories initialized with the same normalized parallel velocity, \(\widehat v_\parallel=0.05\), and different magnetic moments. For \(\widehat\mu=0.001\), the particle circulates poloidally and \(v_\parallel\) retains its sign. For \(\widehat\mu=0.01\), the particle reverses its parallel motion at the mirror points and traces a banana orbit in the \((R,Z)\) plane. This transition is consistent with conservation of the equilibrium energy, \(H_0=m_{\rm EP}v_\parallel^2/2+\mu B_0\). At fixed initial \(v_\parallel\), a larger magnetic moment reduces the increase in \(B_0\) required for reflection.
For the two cases, the particles start from the same location. 
In the thin-orbit approximation, the passing--trapped boundary is obtained by setting $v_\parallel=0$ at the maximum field strength on the launch flux surface.
The critical magnetic moment for passing and trapped particles is
\begin{equation}
    \mu_c =  \frac{m_{\mathrm{EP}}v_\parallel^2}{2(B_{\mathrm{max}}-B_{\mathrm{init}})},
\end{equation}
where $B_{\mathrm{init}}$ is the magnetic field strength at initial location and $B_{\mathrm{max}}$ is the maximum magnetic field strength at the launch magnetic flux surface. With a normalized parallel velocity $0.05$, the critical normalized magnetic moment is $\hat{\mu}_c=0.00617$ at this start location. Therefore, the orbit behaviors of the two particles with different initial magnetic moment but same parallel velocity are correct in the simulations.

\begin{figure}[tbp]
  \centering
  \includegraphics[width=0.65\linewidth]{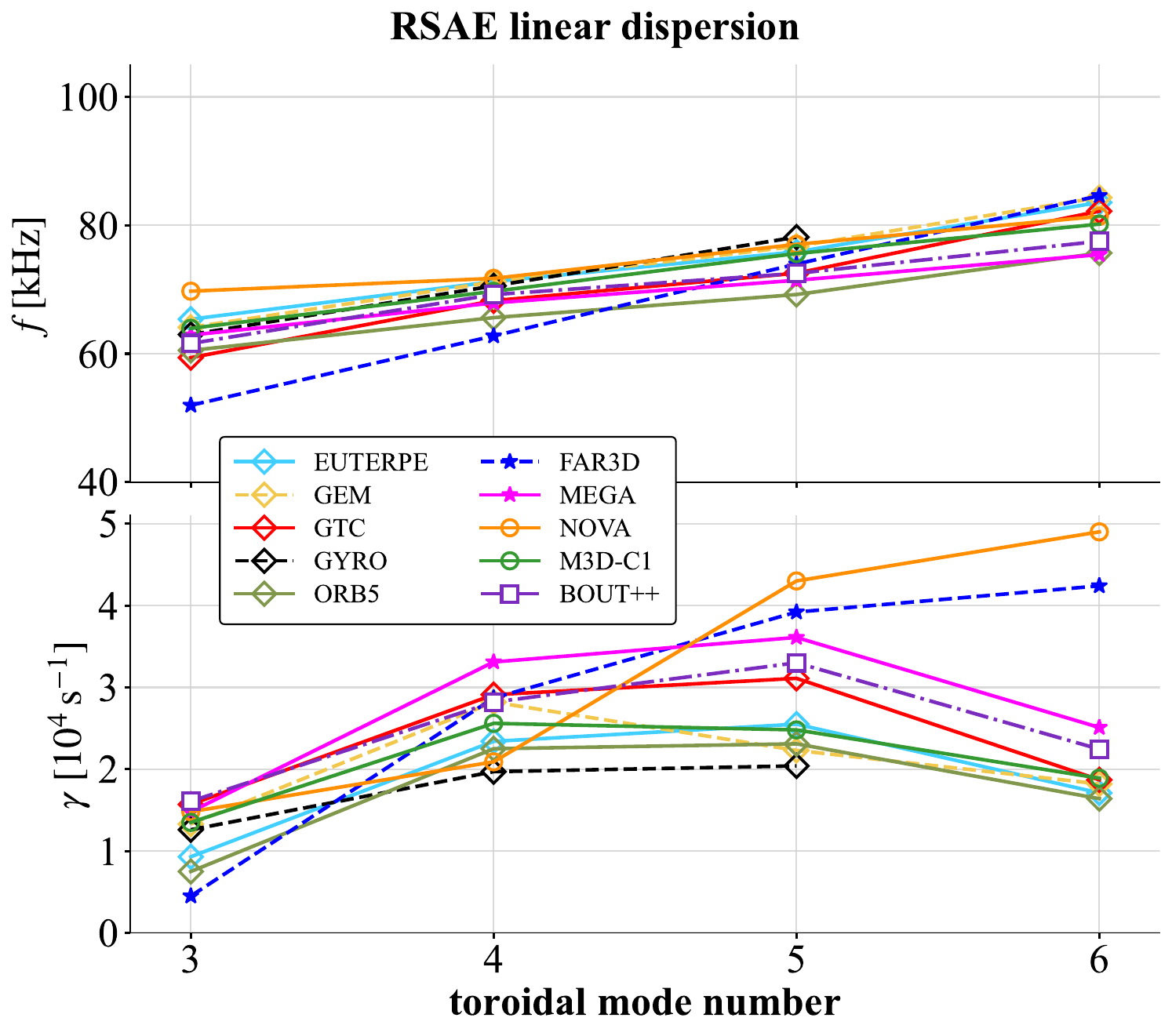}
  \caption{RSAE mode frequency and linear growth rate as functions
  of toroidal mode number. BOUT++ results are compared with the
  published calculations. Reference
  calculations are reproduced from Ref.~\cite{liu2022hybrid} and
  identified in the legends.}
  \label{fig:rsae-dispersion}
\end{figure}

\subsection{Symmetry-based marker recycling}
\label{subsec:marker-recycling}

For approximately up--down-symmetric equilibria like tokamak, a symmetry-based boundary option recycles markers that reach either global radial boundary. In physical flux coordinates, the map is
\begin{equation}
  (\psi_p,\theta,\varphi,v_\parallel,\mu,F,w)
  \longrightarrow
  (\psi_p,-\theta,\varphi,v_\parallel,\mu,F,0),
  \label{eq:reinjection}
\end{equation}
where $\psi_p$ is the poloidal magnetic flux, $\theta$ and $\varphi$ are the poloidal and physical toroidal angles, and $F$ is the marker's total-distribution sampling weight. The map is applied to the last accepted in-domain state; the rejected trial state identifies the inner or outer exit. The physical toroidal angle is preserved through the shifted-coordinate transformation. Neither $v_\parallel$ nor $\mu$ is changed, and resetting $w$ removes the perturbation contribution $\delta W=Fw$ without altering $F$.

Fig.~\ref{fig:particle-reinjection} shows trajectories with inner- and outer-boundary recycling events. After the map, the same marker continues through the remaining integration interval, without creating an additional marker. This procedure provides a numerical boundary treatment for the stated symmetry assumption. It represents neither material-wall interactions nor a physical particle source.
The simulations in this article use symmetry-based marker recycling as the default treatment at both radial boundaries. An optional absorbing boundary condition that permanently removes markers that cross either boundary is also available in the code.

\section{Linear RSAE simulations and benchmarks}
\label{sec:rsae}

Linear RSAE calculations use the DIII-D equilibrium introduced in Section~\ref{sec:single}. The linear weight equation is
\begin{equation}
  \frac{\mathrm{d} w}{\mathrm{d} t}=-\,\delta L\ln f_0,
\end{equation}
with the deposited marker contribution $\delta W_k=F_k w_k$. The definition of the relative weight is unchanged. The mesh resolution is $N_x\times N_y\times N_z=516\times64\times16$, with 10 markers per retained physical cell.
EP FLR effect is included using 4-point gyroaveraging. Background-ion FLR and gyroviscous~\cite{xu2013gyro,xi2013impact} corrections are omitted. Dirichlet boundary conditions are imposed on $U$, $\delta P$, $\psi$, and $\phi$ at the radial boundaries.
Normalized resistivity $\hat{\eta}$ is uniform at $10^{-10}$, and normalized hyper-resistivity $\hat{\eta}_H$ is uniform at $1.0\times10^{-14}$.
The poloidal boundaries use the twist-shift condition, and the toroidal direction is periodic. Each calculation starts from a single harmonic of $\psi$ in $z$, with a Gaussian envelope in the $x$ and $y$
coordinates.

Fig.~\ref{fig:rsae-mode-structures} shows the electrostatic potential structures for $n=3$--$6$. The dominant poloidal harmonics are $m=9,12,15,$ and $18$, respectively, and their radial envelopes are localized near the minimum of the $q$ profile. This localization and the corresponding harmonic sequence are characteristic of the RSAEs in the reversed-shear equilibrium.
Fig.~\ref{fig:rsae-dispersion} compares the BOUT++ predictions for the RSAE frequency and linear growth rate with published results. The frequency increases with toroidal mode number from $n=3$ to $n=6$ and lies within the range of published values at each $n$. The BOUT++ growth rate peaks at $n=5$ and decreases at $n=6$ due to FLR effect.

\section{Linear TAE simulations}
\label{sec:tae}

\subsection{Benchmark configuration and temperature dependence}

We also performed $n=6$ TAE simulations using the ITPA configuration~\cite{konies2018benchmark,liu2022hybrid}, with
\begin{equation}
  q(\psi_t)=1.71+0.16\psi_t.
  \label{eq:tae-q-profile}
\end{equation}
The background ions are hydrogen, with spatially uniform density
$n_i=2\times10^{19}\,\mathrm{m^{-3}}$ and temperatures
$T_i=T_e=1\,\mathrm{keV}$. Thus, the background thermal-pressure gradient does not support an instability drive. The EPs are deuterium, with density profile
\begin{equation}
  n_{\rm EP}(\psi_t)=n_{\rm ref}\,0.521298
  \exp\!\left[
    -0.6664\tanh\!\left(
      \frac{\sqrt{\psi_t}-0.49123}{0.198739}
    \right)
  \right],
  \label{eq:tae-density}
\end{equation}
where $n_{\rm ref}=1.4431\times10^{17}\,\mathrm{m^{-3}}$ and $\psi_t$ is the normalized toroidal magnetic flux. 
The EP temperature $T_{\mathrm{EP}}$ is uniform in space and is varied from $200\,\mathrm{keV}$ to $800\,\mathrm{keV}$ while the density profile is held fixed.
Consequently, the scan changes both the resonant particle speeds and the energetic-ion pressure.
The nominal mesh resolution is $N_x\times N_y\times N_z = 516\times64\times16$, with five markers per retained physical cell. Boundary conditions and resistivity and are the same as in the RSAE calculations. Normalized hyper-resistivity is $\hat{\eta}_H=5\times10^{-14}$. All BOUT++ TAE results reported here use the ZLR limit: the fields and pressure moments are evaluated at the gyrocenter, without a finite-radius gyro-average. Magnetic drifts and finite orbit excursions remain in the gyrocenter characteristics.

\begin{figure}[tbp]
  \centering
  \includegraphics[width=1\linewidth]{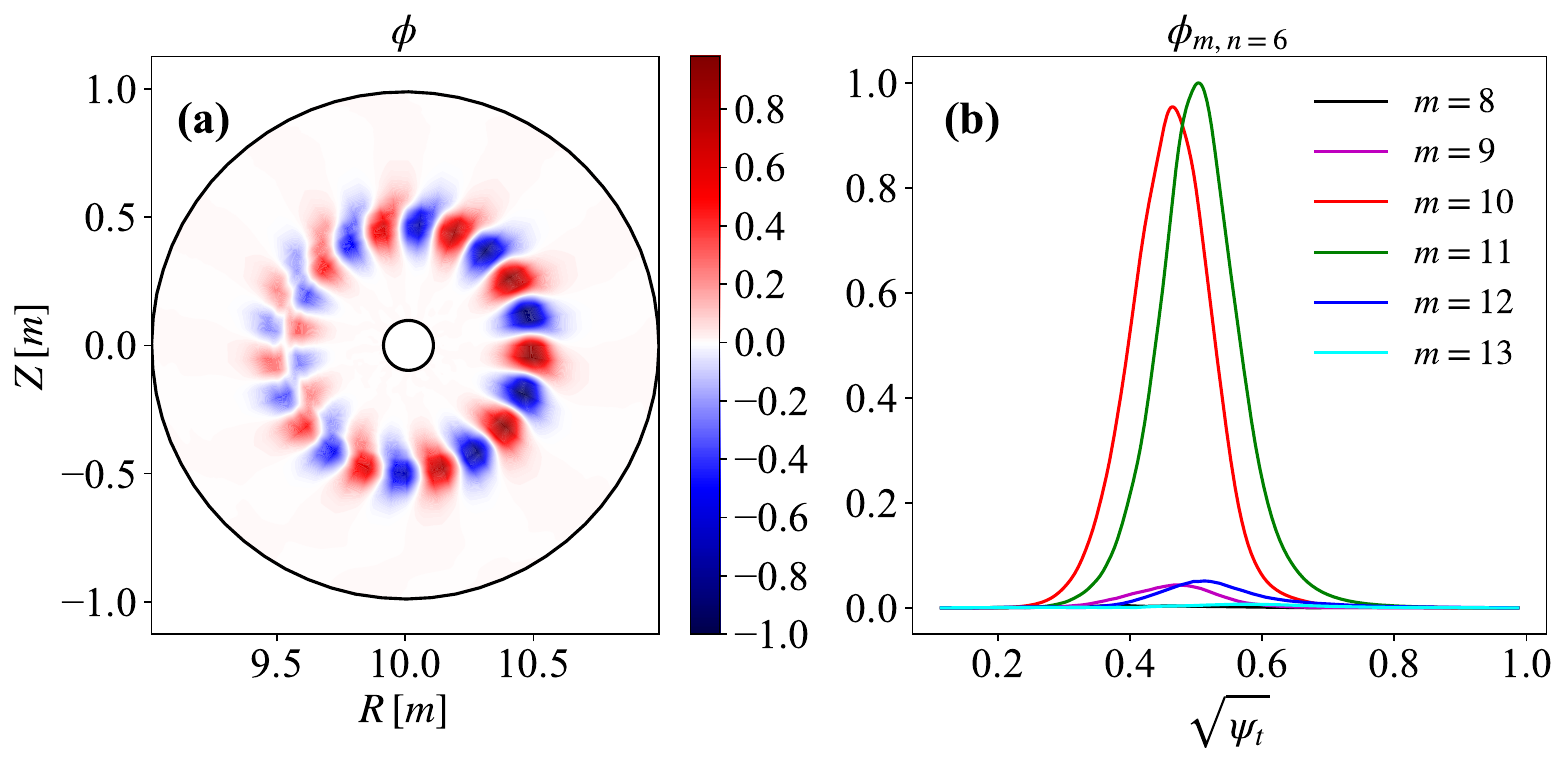}
  \caption{Structure of the $n=6$ TAE at
  $T_{\mathrm{EP}}=400\,\mathrm{keV}$ in the ZLR calculation. (a) Perturbed electrostatic potential $\phi$ in the poloidal plane. (b) Radial envelopes of the poloidal harmonics, showing the dominant components $m=10$ and $m=11$.}
  \label{fig:tae-n6}
\end{figure}

\begin{figure}[tbp]
  \centering
  \includegraphics[width=0.9\linewidth]{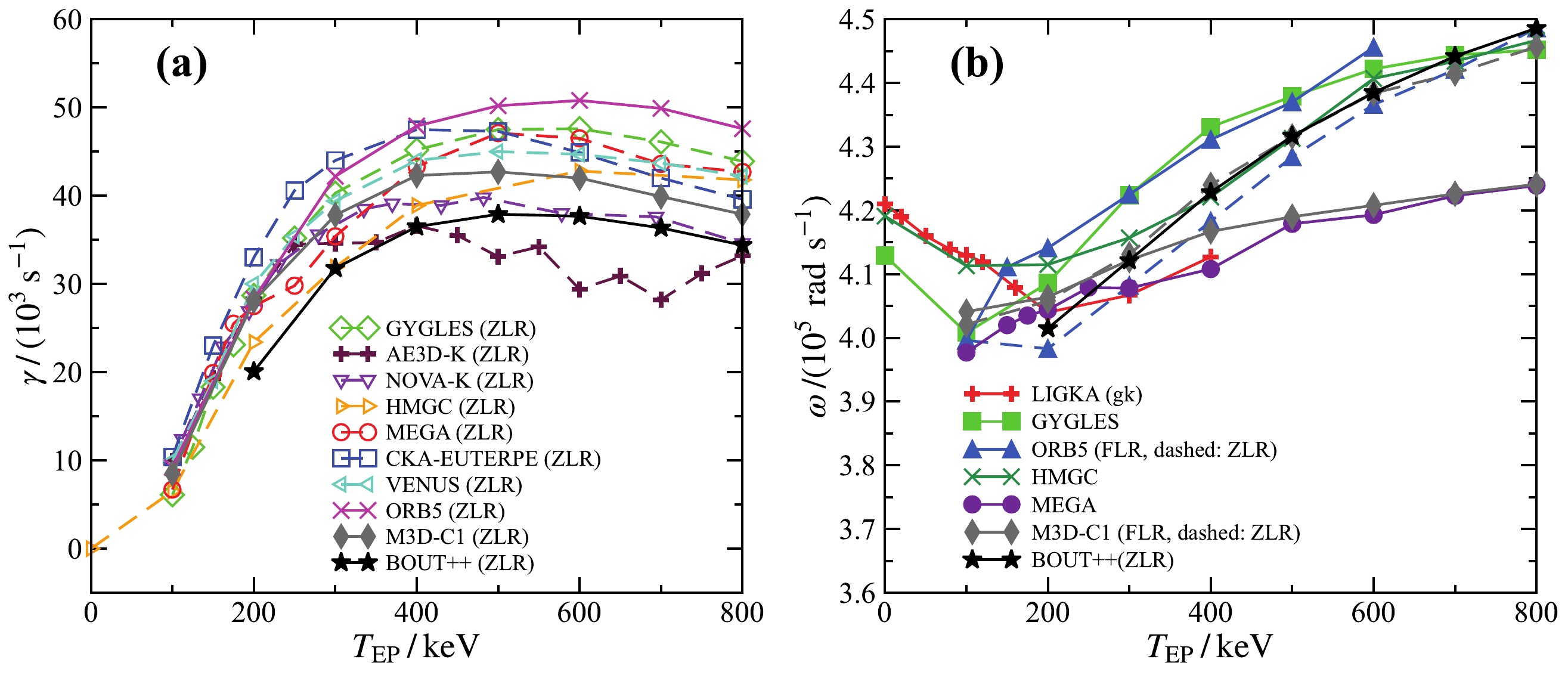}
  \caption{Dependence of (a) the linear growth rate and (b) the
  mode frequency of the $n=6$ TAE on EP temperature.
  Black stars are the BOUT++ ZLR results. Reference
  calculations are reproduced from Ref.~\cite{liu2022hybrid}.}
  \label{fig:tae-dispersion}
\end{figure}

The poloidal structure of $\phi$ for $T_{\mathrm{EP}}=400\,\mathrm{keV}$ is shown in Fig.~\ref{fig:tae-n6}(a). At $\sqrt{\psi_t}=0.5$, For this equilibrium, the safety factor $q$ is around 1.75. Here exist a TAE gap for $m=10,\,11$ and $n=6$ shear-Alfv\'en continuum branches~\cite{liu2024development}. 
As shown in Fig.~\ref{fig:tae-n6}(b), BOUT++ simulation shows the consistent result with theoretical analysis that the dominant poloidal modes are $m=10$ and $m=11$.  
The temperature dependence of the growth rate and mode frequency is compared with the reference calculations in Fig.~\ref{fig:tae-dispersion}. Over the range $200$--$800\,\mathrm{keV}$, the TAE frequency increases with energetic-ion temperature and closely follows the M3D-C1-K ZLR result.  Both codes predict a maximum growth rate near
$500\,\mathrm{keV}$, although BOUT++-K gives lower growth rates.
The black stars denote the BOUT++-K results, and the comparison series are taken from Ref.~\cite{liu2022hybrid}. These results support the ability of BOUT++-K to capture the linear TAE response to energetic ions. The following subsection examines the sensitivity of the growth rate to hyper-resistivity.

\subsection{Sensitivity to hyper-resistivity}

In the simulations, we found that hyper-resistivity smooths fine-scale structures and changes the linear growth rate. Hyper-resistivity is illustrated as electron anomalous viscosity and plays an important role in ELM profile relaxation~\cite{xu2010nonlinear} and magnetic reconnection~\cite{che2011current}.  
For the $n=6$ TAE at an EP temperature of $400\,\mathrm{keV}$, we scan the normalized hyper-resistivity $\widehat{\eta}_H$ from $10^{-15}$ to $2\times10^{-13}$ while holding all other inputs fixed. 
In locally uniform geometry, the hyper-resistive term in Eq.~\eqref{eq:psi-fluid} damps magnetic perturbations at a rate proportional to ${\eta}_H k_\perp^4$, acting most strongly at short perpendicular wavelengths.

\begin{figure}[tbp]
  \centering
  \includegraphics[width=\linewidth]{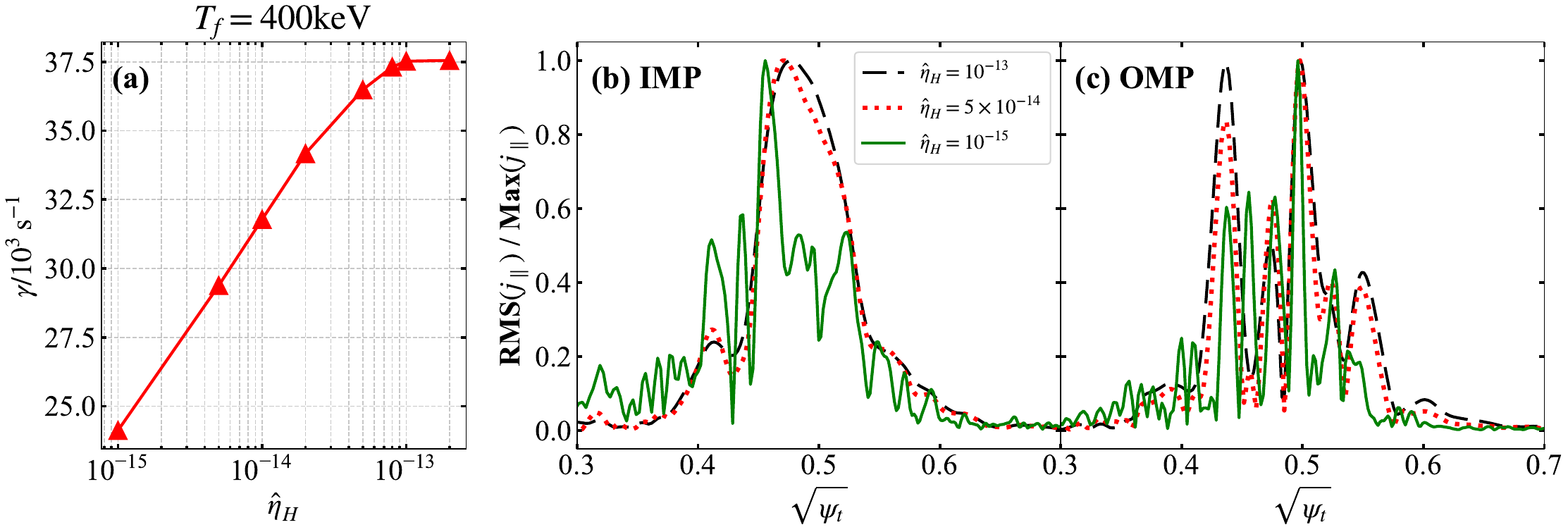}
  \caption{Hyper-resistivity scan for the $n=6$ TAE at an EP temperature of $400\,\mathrm{keV}$ without FLR effect. (a) Linear growth rate $\gamma$ versus the normalized hyper-resistive coefficient $\widehat{\eta}_H$. (b,c) Normalized root-mean-square profiles of the perturbed parallel current at the inner (IMP) and outer (OMP) midplanes, versus $\sqrt{\psi_t}$. The black dash-dotted, red dotted and green solid curves correspond to $\widehat{\eta}_H=10^{-13}$, $5\times10^{-14}$ and $10^{-15}$, respectively.}
  \label{fig:hyperresistivity}
\end{figure}

Fig.~\ref{fig:hyperresistivity}(a) shows that the linear growth rate rises from approximately $2.4\times10^4\,\mathrm{s}^{-1}$ at $\widehat{\eta}_H=10^{-15}$ to $3.75\times10^4\,\mathrm{s}^{-1}$ at $10^{-13}$ and changes little with further increases over the range shown. 
The normalized current profiles reveal how the radial structure changes over the same scan. At the inner midplane indicated by Fig.~\ref{fig:hyperresistivity}(b), the profile at $10^{-15}$ has several closely spaced peaks. At $5\times10^{-14}$ and $10^{-13}$, these give way to a smooth main peak near $\sqrt{\psi_t}=0.5$. At the outer midplane shown in Fig.~\ref{fig:hyperresistivity}(c), a peak near $\sqrt{\psi_t}=0.5$ persists at all three coefficients, while the peak near $0.44$ becomes more prominent relative to it.


The increase in TAE growth rate accompanies smoother current profiles at both midplanes. Finite-marker sampling introduces noise into the deposited EP pressure, which couples to the electromagnetic fields through the fluid equations. Hyper-resistive damping of short-wavelength magnetic perturbations may reduce the influence of this noise on the computed mode. GMEC also employs numerical smoothing to control PIC noise, applying perpendicular diffusion to the EP pressure perturbation that enters the vorticity equation~\cite{liu2024development}. In BOUT++-K, hyper-resistivity also modifies the inductive parallel electric field acting on the energetic ions through $\partial A_\parallel/\partial t$ in Eq.~\eqref{eq:electric-field}. The plateau indicates weak growth-rate sensitivity to $\widehat{\eta}_H$ over this interval at the mesh resolution and marker number used here.

\section{Conclusions}
\label{sec:conclusions}

BOUT++-K couples energetic-ion gyrocenter motion to reduced-MHD fields on the field-aligned mesh of BOUT++. The fields drive the marker-based $\delta f$ response, and the parallel and perpendicular EP pressure moments feed back on the fluid vorticity. Single-particle tests in the DIII-D equilibrium recover passing and magnetically trapped orbits. Boundary tests demonstrate marker recycling at both radial boundaries.

Two benchmarks test the coupled response. In the DIII-D discharge \#159243 equilibrium, the RSAEs for $n=3$--$6$ localize near the minimum of the safety factor, and their frequencies increase with $n$ within the range of published values. In the circular-equilibrium $n=6$ TAE case, BOUT++-K resolves the coupled $m=10$ and $m=11$ harmonics. Its frequency closely follows the M3D-C1-K ZLR result over $200$--$800\,\mathrm{keV}$, and both codes predict a linear growth rate maximum near $500\,\mathrm{keV}$, but BOUT++-K gives lower growth rates. The reliance on hyper-resistivity is illustrated. Together, the benchmarks support the use of BOUT++-K to predict linear mode structure, frequency and trends in EP-driven growth in these equilibria.

We plan to extend the particle domain across the separatrix into the scrape-off layer (SOL) and to develop a full-$f$ formulation that evolves the entire particle distribution in the presence of sources and losses along open field lines. For long orbit integrations, we will assess Boris-type pushers for full-orbit motion and symplectic integrators for the gyrocenter equations by measuring drift in energy and canonical toroidal momentum in a static, axisymmetric equilibrium. GPU acceleration of particle pushing, field gathering and pressure deposition will target the cost of simulations with larger marker populations.

Coupling the EP model to existing BOUT++ models of edge-localized modes (ELMs) would allow us to determine how EP affects peeling--ballooning stability in the pedestal. Building on the BOUT++ fluid studies of impurity effects on peeling--ballooning modes~\cite{li2026impact}, we plan to treat impurity ions as a gyrokinetic species. This extension would allow us to investigate how impurity orbits affect ELM stability, how edge turbulence transports impurities and how the impurity response modifies the fluctuations that drive that transport.

\ack

We thank Haotian Chen and Meng Chit Ho, Shiyang Liu, Guoyong Fu, Zeyu Li and Yumeng Chen for useful discussions. 
We are grateful to the BOUT++ development team.
This research is supported by the National MCF R\&D Program under Grant Number 2024YFE03230400. 
The numerical calculations were performed on the Siyuan High Performance Computing Cluster at Shanghai Jiao Tong University.

\appendix
\section{Normalization and dimensional quantities}
\label{apx:normalization}

The reference scales are
\begin{equation}
  V_A=\frac{\bar B}{\sqrt{\mu_0m_i\bar n}},
  \qquad \tau_A=\frac{\bar L}{V_A},
\end{equation}
where $m_i$ is the background-ion mass. Pressure is normalized as
\begin{equation}
  \widehat P=\frac{2\mu_0P}{\bar B^2}.
  \label{eq:pressure-normalization}
\end{equation}
The principal normalizations are listed in Table~\ref{tab:normalization}. $\bar B$ is the constant reference field.

The EP energy is normalized to $m_{\rm EP}V_A^2$,
\begin{equation}
  \widehat H_0=\frac{H_0}{m_{\rm EP}V_A^2}
    =\frac{\widehat v_\parallel^2}{2}
     +\widehat\mu\,\widehat B_0.
  \label{eq:normalized-ep-energy}
\end{equation}
Thus the input values for a single particle specify $\widehat v_\parallel$ and $\widehat\mu$, rather than dimensional velocity or magnetic moment. The EP density convention ensures
\begin{equation}
  \widehat n_{\rm EP}\widehat T_{\rm EP}
     =\frac{2\mu_0n_{\rm EP}T_{\rm EP}}{\bar B^2},
\end{equation}
which is the pressure normalization used by the fluid solver. The signed orbit parameter is
\begin{equation}
  \rho^*=\frac{m_{\rm EP}V_A}{q_{\rm EP }\bar B\bar L}.
\end{equation}
It retains the charge sign, whereas the Larmor radius in Eq.~\eqref{eq:larmor-radius} is non-negative.


\begin{table}[t]
  \caption{Normalization conventions. Temperatures are expressed in energy units.}
  \label{tab:normalization}
  \centering
  \begin{tabular}{ll}
    \hline
    Quantity & Dimensionless form \\
    \hline
    Position and time & $\widehat{\boldsymbol X}=\boldsymbol X/\bar L$,\quad $\widehat t=t/\tau_A$ \\
    Magnetic field & $\widehat B=B/\bar B$ \\
    Electrostatic potential & $\widehat\phi=\phi/(\bar B V_A\bar L)$ \\
    Parallel vector potential & $\widehat A_\parallel=A_\parallel/(\bar B\bar L)$ \\
    Thermal and EP pressure & $\widehat P=2\mu_0P/\bar B^2$ \\
    EP parallel velocity & $\widehat v_\parallel=v_\parallel/V_A$ \\
    EP magnetic moment & $\widehat\mu=\mu\bar B/(m_{\rm EP}V_A^2)$ \\
    EP temperature & $\widehat T_{\rm EP}=T_{\rm EP}/(m_{\rm EP}V_A^2)$ \\
    EP density in moment normalization & $\widehat n_{\rm EP}=2m_{\rm EP}n_{\rm EP}/(m_i\bar n)$ \\
    Resistivity & $\widehat\eta=\eta/(\mu_0V_A\bar L)$ \\
    Hyper-resistivity & $\widehat\eta_H=\eta_H/(\mu_0V_A\bar L^3)$ \\
    Viscosity & $\widehat\nu=\nu/(V_A\bar L)$ \\
    Larmor radius & $\widehat\rho_L=\rho_L/\bar L$ \\
    \hline
  \end{tabular}
\end{table}

\section{Field-aligned coordinates}
\label{apx:coordinate}

The coordinate convention follows the BOUT++ field-aligned formulation~\cite{dudson2009bout++}.
The expressions below refer to the prescribed axisymmetric equilibrium.

\subsection{Coordinate map and equilibrium field}

Let $\psi_p$ be the poloidal magnetic flux in the convention $|\nabla\psi_p|=R|B_{\rm pol}|$, $\theta$ a periodic poloidal coordinate and $\varphi$ the physical toroidal angle. In the orthogonal flux-coordinate representation, the poloidal arc-length element is $\mathrm d\ell_{\rm pol}=h_\theta\,\mathrm d\theta$, where $h_\theta>0$. The signed poloidal and toroidal field components are denoted by $B_{\rm pol}$ and $B_{\rm tor}$, and $B_0^2=B_{\rm pol}^2+B_{\rm tor}^2$. The local field-line pitch and its accumulated toroidal angle are
\begin{align}
  \nu(\psi_p,\theta)
  &=\frac{\boldsymbol B_0\cdot\nabla\varphi}
          {\boldsymbol B_0\cdot\nabla\theta}
    =\frac{B_{\rm tor}h_\theta}{B_{\rm pol}R},
    \label{eq:coordinate-pitch}\\
  \chi(\psi_p,\theta)
  &=\int_{\theta_0}^{\theta}
       \nu(\psi_p,\theta')\,\mathrm d\theta'.
    \label{eq:coordinate-accumulated-pitch}
\end{align}
Thus $\nu=\mathrm d\varphi/\mathrm d\theta$ along an equilibrium field line. The coordinate $\theta$ parametrizes a poloidal circuit; uniform computational spacing in $\theta$ does not require uniform spacing in the geometric poloidal angle.

With $\sigma =B_{\rm pol}/|B_{\rm pol}|$, the field-aligned coordinates are
\begin{equation}
  x=\sigma(\psi_p-\psi_{p0}),\qquad
  y=\theta,\qquad
  z=\sigma\bigl[\varphi-\chi(\psi_p,\theta)\bigr].
  \label{eq:coordinate-map}
\end{equation}
Here $\psi_{p0}$ and $\theta_0$ are reference values, and $\sigma$ is constant within the coordinate patch. The radial coordinate increases outwards. 
The equilibrium flux $\psi_p$ is distinct from the evolved magnetic perturbation $\psi$ in section~\ref{sec:fluid}.

For $u^i=(x,y,z)$, define the coordinate basis and reciprocal basis by $\boldsymbol e_i=\partial\boldsymbol r/\partial u^i$ and $\boldsymbol e^i=\nabla u^i$. The equilibrium field has the Clebsch representation
\begin{equation}
  \boldsymbol B_0=\nabla z\times\nabla x
       =\frac{\boldsymbol e_y}{\mathcal J},
  \qquad
  \mathcal J^{-1}=(\nabla x\times\nabla y)\cdot\nabla z
       =\frac{B_{\rm pol}}{h_\theta}.
  \label{eq:coordinate-clebsch}
\end{equation}
The Jacobian $\mathcal J=h_\theta/B_{\rm pol}$ is signed in the $y=\theta$ convention. Physical volumes use
\begin{equation}
  \mathrm dV=|\mathcal J|\,\mathrm dx\,\mathrm dy\,\mathrm dz.
  \label{eq:coordinate-volume}
\end{equation}
For $B_{\rm pol}<0$, reversing the poloidal coordinate to $\eta=\sigma\theta$ gives the equivalent right-handed representation with positive Jacobian $h_\theta/|B_{\rm pol}|$. The formulas here retain $y=\theta$ and its signed Jacobian.

\subsection{Metric and differential operators}

The integrated local shear is
\begin{equation}
  I(\psi_p,\theta)=\frac{\partial\chi}{\partial\psi_p}
     =\int_{\theta_0}^{\theta}
        \frac{\partial\nu(\psi_p,\theta')}{\partial\psi_p}
        \,\mathrm d\theta'.
  \label{eq:coordinate-integrated-shear}
\end{equation}
The covariant and contravariant metrics are $g_{ij}=\boldsymbol e_i\cdot\boldsymbol e_j$ and $g^{ij}=\nabla u^i\cdot\nabla u^j$, with $g_{ik}g^{kj}=\delta_i^{\,j}$. For the orthogonal flux-coordinate construction used above,
\begin{equation}
  g_{ij}=
  \begin{pmatrix}
    I^2R^2+(RB_{\rm pol})^{-2} & \sigma I\nu R^2 & IR^2\\
    \sigma I\nu R^2 & \mathcal J^2B_0^2 & \sigma\nu R^2\\
    IR^2 & \sigma\nu R^2 & R^2
  \end{pmatrix},
  \label{eq:coordinate-covariant-metric}
\end{equation}
and
\begin{equation}
  g^{ij}=
  \begin{pmatrix}
    (RB_{\rm pol})^2 & 0 & -I(RB_{\rm pol})^2\\
    0 & h_\theta^{-2} & -\sigma\nu h_\theta^{-2}\\
    -I(RB_{\rm pol})^2 & -\sigma\nu h_\theta^{-2}
      & I^2(RB_{\rm pol})^2+\dfrac{B_0^2}{(RB_{\rm pol})^2}
  \end{pmatrix}.
  \label{eq:coordinate-contravariant-metric}
\end{equation}
In particular, $\det(g_{ij})=\mathcal J^2$. The off-diagonal entries describe the non-orthogonality introduced by following the equilibrium field.

A vector is represented as $\boldsymbol V=V^i\boldsymbol e_i=V_i\nabla u^i$, where $V_i=g_{ij}V^j$; repeated indices are summed. For a scalar $Q$,
\begin{equation}
  \nabla Q=(\partial_iQ)\nabla u^i,\qquad
  \nabla\cdot\boldsymbol V
       =\frac{1}{\mathcal J}\partial_i(\mathcal J V^i),
  \qquad \partial_i\equiv\frac{\partial}{\partial u^i}.
  \label{eq:coordinate-gradient-divergence}
\end{equation}
Equation~\eqref{eq:coordinate-clebsch} then gives the equilibrium parallel derivative and parallel divergence,
\begin{equation}
  \partial_{\parallel0}Q
     =\boldsymbol b\cdot\nabla Q
     =\frac{1}{\mathcal J B_0}\frac{\partial Q}{\partial y},
  \qquad
  \nabla\cdot(Q\boldsymbol b)
     =B_0\,\partial_{\parallel0}\!\left(\frac{Q}{B_0}\right).
  \label{eq:coordinate-parallel-operators}
\end{equation}
Thus a field-aligned mesh places the equilibrium parallel derivative along one coordinate direction while retaining the geometry in its metric factors. The geometrical perpendicular operator can be written in divergence form as
\begin{equation}
  \nabla\cdot\nabla_\perp Q
    =\frac{1}{\mathcal J}\partial_i
       \left[\mathcal J\left(g^{ij}-b^ib^j\right)\partial_jQ\right],
  \qquad
  b^i=\frac{\delta_y^{\,i}}{\mathcal J B_0}.
  \label{eq:coordinate-perpendicular-operator}
\end{equation}
For particles, the coordinate rates are $\dot u^i=\dot{\boldsymbol X}\cdot\nabla u^i$. The velocity $v_\parallel=\dot{\boldsymbol X}\cdot\boldsymbol b$ associated with parallel motion is therefore distinct from a coordinate rate such as $\dot y$.

\subsection{Shifted metric and twist-shift periodicity}

The accumulated pitch also defines the toroidal coordinate used in a locally shifted representation,
\begin{equation}
  z_s=z+\sigma\chi=\sigma\varphi,\qquad
  \texttt{zShift}=\sigma\chi,\qquad
  I=\frac{\partial\,\texttt{zShift}}{\partial x}.
  \label{eq:coordinate-zshift}
\end{equation}
The corresponding chain rule is
\begin{align}
  \left.\frac{\partial}{\partial x}\right|_{y,z}
    &=\left.\frac{\partial}{\partial x}\right|_{y,z_s}
       +I\frac{\partial}{\partial z_s},
       \nonumber\\
  \left.\frac{\partial}{\partial y}\right|_{x,z}
    &=\left.\frac{\partial}{\partial y}\right|_{x,z_s}
       +\sigma\nu\frac{\partial}{\partial z_s}.
  \label{eq:coordinate-shifted-derivatives}
\end{align}
Shifted-metric radial stencils compare neighbouring radial points after the appropriate toroidal shifts. This removes the accumulated coordinate shear from the local radial basis while retaining field-line connectivity through the shifts. It does not impose vanishing physical magnetic shear.

For a closed flux surface, define the signed safety factor and the net toroidal shift by
\begin{equation}
  q(\psi_p)=\frac{1}{2\pi}
      \int_{\theta_0}^{\theta_0+2\pi}\nu(\psi_p,\theta)\,\mathrm d\theta,
  \qquad
  \Delta_z(\psi_p)=2\pi\sigma q(\psi_p).
  \label{eq:coordinate-safety-factor}
\end{equation}
The quantity $\Delta_z$ is the change in \texttt{zShift} over a poloidal circuit, corresponding to \texttt{ShiftAngle}. Physical periodicity at fixed toroidal angle becomes the twist-shift condition
\begin{equation}
  Q(x,y+2\pi,z)=Q(x,y,z+\Delta_z),
  \label{eq:coordinate-twist-shift}
\end{equation}
with toroidal arguments taken modulo the simulated toroidal period. This condition connects the two ends of a field-aligned poloidal domain.

Finally, the physical toroidal angle is recovered from
\begin{equation}
  \varphi=\sigma z+\chi(\psi_p,\theta).
  \label{eq:coordinate-physical-angle}
\end{equation}
This inverse map defines fixed-$\varphi$ sections for mode analysis and preserves the physical toroidal angle when a marker is mapped between poloidal positions. Scalar fields follow the coordinate map, whereas vector components must also transform with their basis. The same distinction applies to field gathering, pressure deposition and particle motion.

\section{Numerical implementation}
\label{sec:numerics}

\subsection{Field gathering and marker integration}
\label{apx:field gathering}

Markers are stored in the field-aligned coordinates of Appendix~\ref{apx:coordinate}. An optional loading buffer leaves $N_{\rm buffer}$ radial grid layers empty at each radial boundary at initialization. The mesh is partitioned along $x$ and $y$, and each marker is assigned to the MPI rank containing its gyrocenter.

Field gathering and pressure deposition use all in-domain points of the four-point Larmor ring, including points on neighboring ranks. At the poloidal twist-shift boundary, the toroidal shift is applied at each radial node before interpolation. At a physical radial boundary, each of the $N_{\rm valid}>0$ retained ring points receives weight $1/N_{\rm valid}$. If all four points fall outside the domain, pressure is deposited at the gyrocenter. In each case the deposition weights sum to unity, giving the volume-integrated parallel pressure in Eq.~\eqref{eq:deposition-integral}. The same identity holds for the perpendicular pressure with $\mu_p B_0(\boldsymbol X_p)$ in place of $m_{\rm EP}v_{\parallel p}^2$.

At each marker, the equilibrium fields and their gradients are evaluated from the same local interpolation polynomials. Derivatives and vector components are expressed in a common local basis, and the interpolated field direction is normalized using the local metric. Torsion follows from Eq.~\eqref{eq:torsion}. The perturbation fields are reconstructed from the $A_\parallel$ and $\phi$ used by the fluid solver.

Markers advance in frozen mesh fields using either explicit fourth-order Runge--Kutta integration with a optional second-order one. Limits on coordinate displacement and velocity change determine the particle sub-step, with the final sub-step shortened to reach the coupling time. At each integration stage, the gyro-ring positions, interpolated fields and gyrocenter characteristics are evaluated at the current marker state.

\subsection{Time coupling between the fluid and energetic particles}
\label{subsec:time-coupling}

For the prescribed time-independent equilibrium, let $u=(Y,Z)$ denote the fluid and marker states and $D(Y,Z)$ the deposited EP pressure response. The coupled equations and the vector fields for their two sub-steps are
\begin{align}
  \dot Y = a(Y,Z) \equiv F\bigl(Y,D(Y,Z)\bigr), \qquad
  \dot Z = b(Y,Z) \equiv G(Y,Z), \label{eq:coupled-system}
\end{align}
\begin{align}
  A(u) = (a,0), \qquad B(u)=(0,b). \label{eq:split-subflows}
\end{align}
During the fluid sub-step $A$, PVODE advances $Y$ implicitly with marker coordinates, weights and event counters fixed. Any dependence of $D$ on the trial fluid state is evaluated at each right-hand-side call. During the particle sub-step $B$, the particles sample the frozen fields as described in Appendix~\ref{apx:field gathering}. The inductive electric field is evaluated from the Ohm's law equation right-hand side at that field state.

Let $\Phi_X^\tau$ denote the flow of the vector field $X$ over time $\tau$. For a coupling interval $h$, the \texttt{Lie}~\cite{trotter1959product} and \texttt{Strang}~\cite{strang1968construction} updates are
\begin{equation}
  \mathcal L_h=\Phi_B^h\circ\Phi_A^h,\qquad
  \mathcal S_h=\Phi_A^{h/2}\circ\Phi_B^h\circ\Phi_A^{h/2}.
  \label{eq:strang-sequence}
\end{equation}
In the \texttt{Lie} update, particles sample the endpoint fluid fields, and the pressure deposited at the end of the macro-step enters the next fluid advance. The linear benchmarks use this endpoint ordering with accepted-step coupling. In the \texttt{Strang} update, particles sample the fields from the first fluid half-step, and the updated pressure enters the second fluid half-step.

PVODE may step beyond a requested coupling time and interpolate back to it. Before changing the particle response, the synchronized solver restarts its multi-step history from that endpoint. Only the particle sub-step advances the markers. Diagnostics and restart files use committed states satisfying
\begin{equation}
  t_{\rm fluid}=t_{\rm PVODE}=t_{\rm particles}.
  \label{eq:synchronized-times}
\end{equation}
The output interval, coupling interval and particle sub-step are set independently.

For exact subflows, define the local splitting error as the split state minus the coupled state after one macro-step from $u$. With $[A,B]=B'A-A'B$, where primes denote derivatives with respect to $u$, the two errors are
\begin{align}
  \mathcal L_h(u)-\Phi_{A+B}^h(u)
   &=\frac{h^2}{2}[A,B](u)+O(h^3) =\frac{h^2}{2}
     \begin{pmatrix}-(\partial_Z a)\,b\\[2pt](\partial_Y b)\,a\end{pmatrix}_{u}
     +O(h^3), \label{eq:lie-coupling-error}\\
  \mathcal S_h(u)-\Phi_{A+B}^h(u)
   &=-\frac{h^3}{24}\bigl([A,[A,B]]+2[B,[A,B]]\bigr)(u)+O(h^4).
     \label{eq:strang-coupling-error}
\end{align}
The two components of the leading \texttt{Lie} error arise from the lag in pressure feedback to the fluid and the use of endpoint fields for particle motion. The symmetric \texttt{Strang} update cancels this term.
The leading local splitting error is \(O(h^2)\) for Lie splitting and \(O(h^3)\) for \texttt{Strang} splitting. Over a fixed physical time \(T\), these errors accumulate over \(T/h\) macro-steps, giving global state errors of \(O(h)\) and \(O(h^2)\), respectively, for smooth, stable evolution with sufficiently accurate sub-steps.
This order analysis applies between discrete loss or recycling events. For nonlinear studies of resonant trapping and EP redistribution, the midpoint coupling is preferable for resolving the particle--wave phase. Its accuracy can be assessed by varying $h$ and comparing EP power transfer and the amplitude and timing of mode saturation.

\begin{figure}
    \centering
    \includegraphics[width=1\linewidth]{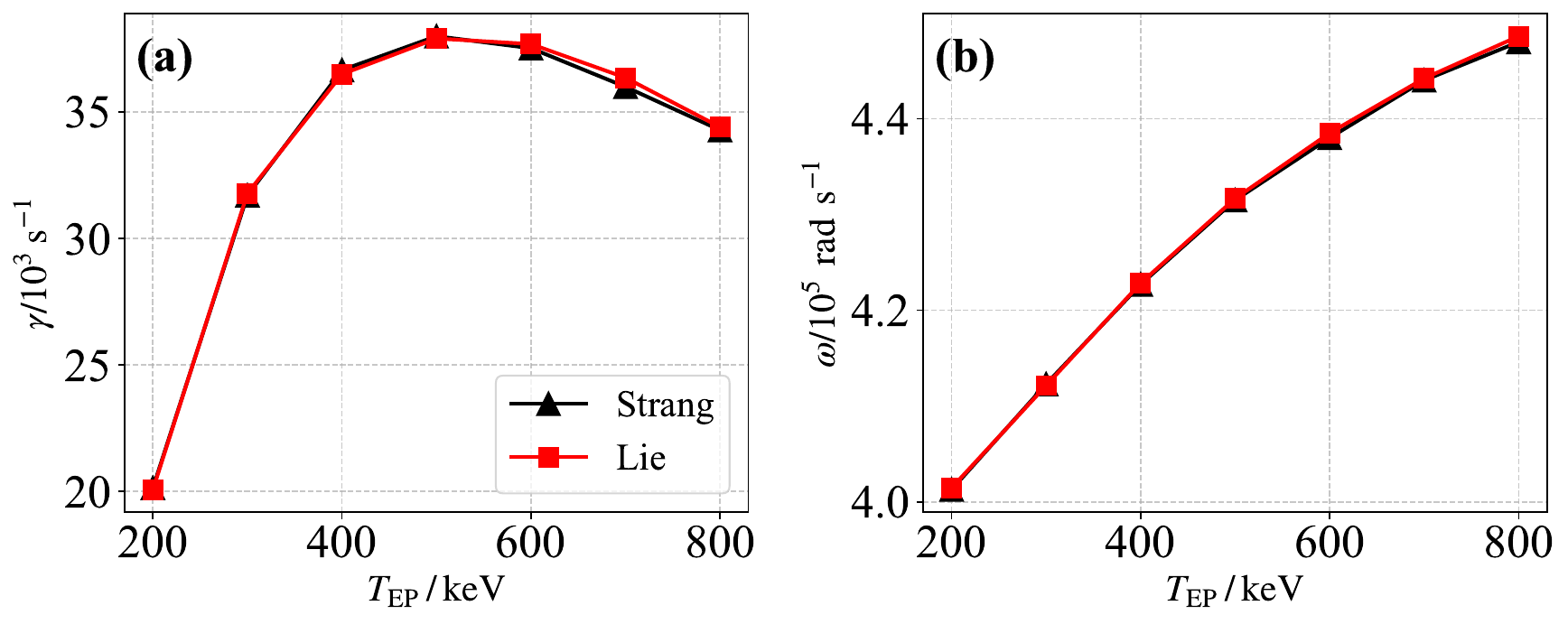}
    \caption{(a) Linear growth rate $\gamma$ and (b) mode frequency $\omega$ of the $n=6$ TAE as functions of EP temperature $T_{\mathrm{EP}}$. Black triangles denote \texttt{Strang} splitting and red squares denote \texttt{Lie} splitting}
    \label{fig:Lie and Strang}
\end{figure}

BOUT++-K supports both \texttt{Lie} and \texttt{Strang} splitting for the fluid--kinetic coupling. To compare the two schemes, we repeated the energetic-particle temperature scan for the $n=6$ TAE in the ITPA equilibrium described in Section~\ref{sec:tae}.
Fig.~\ref{fig:Lie and Strang} shows that the two schemes give nearly identical linear growth rates and mode frequencies over the range $200$--$800\,\mathrm{keV}$. Both predict peak growth near $500\,\mathrm{keV}$ and a mode frequency that increases throughout the scan. In these simulations, \texttt{Strang} splitting required more wall-clock time than \texttt{Lie} splitting with all other parameters fixed. However, for future nonlinear simulations, we prefer \texttt{Strang} splitting.

\bibliographystyle{unsrt}
\bibliography{my}

\end{document}